# Study on the evolution of safety factor and kink modes in tokamak sawtooth discharges under ohmic heating conditions*

SHEN Yong[1, †], DONG Jiaqi[1, 2], HE Hongda[1], SHI Zhongbing[1], MA Ruirui[1], LI Jia[3], HAN Mingkun[1], DENG Wei[1]

1. Southwestern Institute of Physics, Chengdu 610041, China
2. ENN Science and Technology Development Co., Ltd., Langfang 065001, China
3. School of Mathematics and Science, Chengdu University of Technology, Chengdu 610059, China

**Abstract** Sawtooth discharge is an important discharge mode in tokamak experiments. Based on ohmic discharge experiments in the HL-2A tokamak and employing the MHD equilibrium code EFIT and stability code GATO, this study investigates the evolution of kink modes in toakamk sawtooth discharges by simulating and scanning the magnetohydrodynamic (MHD) equilibrium and stability at different axial safety factor ($q_0$) and poloidal beta ($\beta_{\mathrm{p}}$). The results indicate that during the sawtooth quiescent phase, the $q_0$ of circular cross-section plasma typically ranges between $0.6$ and $0.8$, while the $q_0$ of divertor plasma is slightly less than 1, and it relaxes to slightly above 1 when the sawtooth wave collapses. When $q_0 < 1$, an $m = 1/n = 1$ internal kink mode appears in the plasma. If $\beta_{\mathrm{p}} > 0.3$, the mode becomes unstable. As $\beta_{\mathrm{p}}$ increases, the instability continues to develop, and at higher $\beta_{\mathrm{p}}$, the growth of kink instability leads to internal disruptions, triggering sawtooth collapse. Sawtooth discharges are in a dynamic process where the plasma oscillates between unstable (when $q_0 < 1$) and stable (when $q_0 > 1$) states during each sawtooth cycle. As long as the operational $\beta$ limit is not beyond, internal disruptions caused by kink instability do not lead to major disruptions. Whether the plasma disrupts or not depends on whether the kink mode continues to develop, so the operational $\beta$ limit is determined on the base of the kink mode $\beta$ limit when $q_0 \gtrsim 1$. We explained the internal disruptions and sawtooth collapses from the perspective of evolution of kink modes according to experimental and simulation results.

**doi:** 10.7498/aps.75.20260339
**cstr:** 32037.14.aps.75.20260339

**Funds:** Project supported by the National Key R&D Program of China (Grant Nos. 2024YFE03190001, 2024YFE03180200), the National Natural Science Foundation of China (Grant Nos. 12405254, 12305232), and the Innovation Program of Southwestern Institute of Physics (Grant No. 202301XWCX001).

† **Corresponding author:** E-mail: sheny@swip.ac.cn.

# 1 Introduction

Sawtooth oscillations are relaxation oscillations observed in various operating scenarios across all tokamaks. They represent a common class of macroscopic instabilities in magnetically confined plasmas[1]. Sawtooth oscillations can play a beneficial role in burning plasmas, such as by expelling helium ash and tungsten from the core[2]. They can also trigger the transition from low-confinement mode (L-mode) to high-confinement mode (H-mode)[3,4]. However, the kink mode resonant transport and phase space redistribution generated by sawtooth crashes can drive intense fast ion transport[5]. The internal kink growing phase prior to a sawtooth crash results in significant fast ion losses. Large-amplitude sawtooth crashes not only degrade tokamak confinement but also trigger neoclassical tearing modes in adjacent resonant magnetic surfaces[6]. In contrast, small-amplitude sawtooth crashes are considered capable of preventing impurity accumulation in fusion reactors[7]. Particularly for ITER, fusion-generated $\alpha$ particles may lead to excessively long sawtooth periods[8]. In fusion reactions, it is necessary to suppress the detrimental effects of large sawteeth while retaining the benefits of small sawteeth. Consequently, sawtooth oscillation control has attracted considerable interest[9,10], making a detailed physical understanding of sawtooth behavior essential.

Several models have been proposed to explain the mechanism of sawtooth formation, including the Kadomtsev model[11,12], the quasi-interchange model[13], the stochastic magnetic field model[14], the rigid displacement and quasi-interchange flow model[15], the incomplete relaxation model[16], and the Taylor relaxation model[17]. These models explain the principles of sawtooth crashes from different physical perspectives. Based on their respective physical premises or experimental assumptions, these models may not apply to specific situations or may fail to explain certain aspects of the physical mechanisms underlying sawtooth oscillations. For instance, the resistivity considered in the quasi-interchange model may be higher than that in real tokamaks. The widely applied Kadomtsev model posits that sawtooth crashes result from rapid reconnection of helical magnetic fields caused by the development of tearing mode instability at the singular surface where $q = 1$. However, the Kadomtsev model does not provide the trigger conditions for sawtooth crashes or the mechanism determining the sawtooth oscillation period. Sawtooth crashes are often accompanied by precursor and postcursor oscillations of the $m = 1/n = 1$ tearing mode, where $m$ and $n$ denote the poloidal and toroidal mode numbers, respectively. The excitation mechanism is complex and requires further experimental investigation[18]. The $m = 1/n = 1$ internal kink mode also appears in sawtooth discharges. Both kink modes and sawtooth crashes are common magnetohydrodynamic (MHD) instabilities in fusion plasmas. Typically, these two instabilities, including internal and external kink modes and sawtooth crashes, may coexist, with the internal kink mode serving as a precursor to sawtooth crashes. During the quiescent period between two sawtooth crashes, slowly growing kink modes appear and saturate before each crash[19]. Previous studies [4, 20, 21] have investigated the role of kink modes in sawtooth discharges based on experiments, hypothesizing that sawtooth crashes are triggered by the nonlinear evolution of the $m = 1/n = 1$ kink mode. This paper demonstrates the aforementioned phenomena and results through theoretical simulations. Specifically, we use simulations based on experimental parameters to study the impact of kink mode evolution on sawtooth oscillations with precursors.

Furthermore, sawtooth instability theory strongly depends on the value of the safety factor on the magnetic axis ($q_0$) and the details of the safety factor $q$ distribution. Research on sawtooth crashes and their control often involves determining the evolution of $q_0$ and the $q$ profile[22-24]. Experimental measurements of the $q_0$ value after sawtooth crashes have yielded varying results[25-27]. These experimental outcomes may relate to plasma configuration, requiring theoretical confirmation. We will explore the impact of $q_0$ evolution on kink instability and sawtooth crashes during HL-2A sawtooth instability from the perspective of experimental simulation.

Sawtooth discharges can be achieved in plasmas with various configurations[20,21,28], sharing identical or similar basic principles. Since the circular cross-section plasma configuration is the simplest and most representative, we focus on studying the properties of sawtooth discharges in circular cross-section plasmas. We supplement this with selected cases of non-circular cross-section plasmas to elucidate the fundamental common properties and physical mechanisms of sawtooth discharges in tokamak plasmas. Among domestic devices, the HL-2A device has conducted the most extensive, comprehensive, and representative sawtooth discharge experiments with circular and near-circular cross-section configurations[29]. Shen et al.[30] preliminarily studied sawtooth discharges with $q_0 \sim 1$ in the near-circular divertor configuration of the HL-2A device, primarily addressing the role of multi-$n$ kink modes in macroscopic instabilities. This paper extends the study to sawtooth discharges with wide-ranging variations in $q_0$ and $\beta_{\mathrm{p}}$, involving two configurations on HL-2A. This study theoretically simulates and confirms several important experimental phenomena. For instance, the study of $q_0$ evolution reveals that during the sawtooth quiescent period, $q_0$ in circular cross-section plasmas ranges between 0.6 and 0.8, while in divertor plasmas, $q_0$ lies in a range slightly below 1, relaxing to slightly above 1 during sawtooth crashes. Sawtooth discharges can achieve a relatively higher maximum operating $\beta$ compared to non-sawtooth discharges where $q_0 \gg 1$. By comparing and analyzing the device operational $\beta$ limits under sawtooth and non-sawtooth discharge conditions, we reveal the application and significance of sawtooth oscillations in predicting device operational $\beta$ limits. Advanced tokamak devices such as ITER tend to operate most discharges within the sawtooth discharge parameter range[31-34] to achieve greater fusion gain. This paper explains one of the reasons for this tendency from the perspective of the maximum operating $\beta$ achievable by the device.

## 2 MHD Equilibrium Calculation and Parameter Profiles

This study selects representative discharges with typical plasma parameters as the basis for research. We selected HL-2A discharge #9492 with a limiter configuration and discharge #16074 with a divertor configuration. The plasma parameters for discharge #9492 are: plasma current $I_{\mathrm{p}} = 155$ kA, toroidal magnetic field $B_{\mathrm{t}} = 1.24$ T, and ohmic current $I_{\mathrm{oh}} = 19$ kA. The plasma parameters for discharge #16074 are: $I_{\mathrm{p}} = 170$ kA, $B_{\mathrm{t}} = 1.39$ T, and ohmic current $I_{\mathrm{oh}} = 23$ kA. The major and minor radii of the plasma are $R_0 \approx 1.65$ m and $a \approx 0.4$ m, respectively.

Equilibrium reconstruction and calculation are performed by solving the Grad-Shafranov equation[35]. In the cylindrical coordinate system $(R, \varphi, Z)$, we numerically solve the free-boundary axisymmetric equilibrium equation for the poloidal flux $\psi$:

$$R\frac{\partial}{\partial R}\left(\frac{1}{R}\frac{\partial \psi}{\partial R}\right) + \frac{\partial^2 \psi}{\partial Z^2} = -\mu_0 R j_\phi, \tag{1}$$

$$j_\phi = R\frac{\mathrm{d}P}{\mathrm{d}\psi} + \frac{1}{\mu_0 R}F\frac{\mathrm{d}F}{\mathrm{d}\psi}. \tag{2}$$

In the equation, $\psi$ denotes the normalized poloidal magnetic flux, $j_\phi$ represents the toroidal current density, and $\mu_0$ is the permeability of free space. The equation contains two free functions, $P'(\psi)$ and $(F^2(\psi))'$ $(= 2F\frac{\mathrm{d}F}{\mathrm{d}\psi})$, which are defined as

$$P'(\psi) = \sum_{n=0}^{n_p} \alpha_n \psi^n, \tag{3}$$

$$\left(F^2(\psi)\right)' = \sum_{m=0}^{n_F} \beta_m \psi^m. \tag{4}$$

In the equation, $\alpha_n$ and $\beta_m$ denote the coefficients of two polynomial functions. In practical applications, the current density distribution is modeled as follows:

$$j_\phi = j_0 \left[ \beta_p^0 \frac{R}{R_0} + \left(1 - \beta_p^0\right) \frac{R_0}{R} \right] (a + b\psi), \tag{5}$$

Here, $R_0$ denotes the major radius at the magnetic axis, $j_0$ represents the initial current, and $a$ and $b$ are non-zero constants. $\beta_{\mathrm{p}}^0$ is the initial value of the poloidal $\beta$. Once plasma parameters based on typical discharges from actual experiments are specified, including the plasma current $I_{\mathrm{p}}$, toroidal magnetic field $B_{\mathrm{t}}$, and measured poloidal field coil currents, a fixed $q_0$ value and $\beta_{\mathrm{p}}^0$ are provided. When constrained to generate a parabolic current profile in the form shown in Eq. (5), the EFIT code performs equilibrium calculations to produce the desired equilibrium. The EFIT algorithm is an iterative process. Step 1 assumes an initial plasma current distribution $j_\phi^{(0)}$ and sets $n = 1$. Step 2 calculates the magnetic flux at the boundary to serve as the boundary condition. Step 3 solves the Grad-Shafranov equation to obtain the poloidal magnetic flux $\psi^{(n+1)}$ at each grid point, determining the plasma boundary, magnetic axis, and $X$ point. The algorithm then uses an iterative method to solve the least-squares problem and determine relevant parameters. The final step calculates the plasma current density distribution $j_\phi^{(n+1)}$. The algorithm cycles between Step 2 and the final step (incrementing $n$ by 1 in each iteration) until convergence is achieved. Note that current profile optimization is automatically performed by the EFIT code under given conditions, aiming to generate an equilibrium configuration consistent with plasma parameters and measured signals. This optimization can only be successfully implemented and yield an equilibrium consistent with or achievable in experiments when based on the aforementioned series of reasonable (realistic) experimental parameters.

Figures 1(a)–(c) display the safety factor profiles, pressure profiles, and current density profiles for the HL-2A device shot 9492 with an on-axis safety factor of $q_0 = 0.8$ under different $\beta_{\mathrm{p}}$ parameters. The safety factor distribution is primarily influenced by its edge value $q_{95}$. A decrease in $q_{95}$ causes the $q = 1$ magnetic surface to move outward, flattening the $q$ profile in the plasma center. $\beta_{\mathrm{p}}$ significantly affects the parameter profiles. As $\beta_{\mathrm{p}}$ increases, the safety factor profile shows reduced central magnetic shear, the pressure profile becomes increasingly peaked, and the current profile broadens. Ideally, when $q_0$ is fixed, an increase in the poloidal beta is accompanied by an outward shift of the $q = 1$ magnetic surface. Figures 1(d)–(f) show the equilibrium profiles for different $q_0$ parameters when $\beta_{\mathrm{p}} = 0.8$. Figure 1(d) indicates that the q-profile is relatively flat in the plasma core region, and the magnitude of magnetic shear depends on the on-axis safety factor $q_0$. As $q_0$ increases, the magnetic shear tends to decrease because the edge safety factor $q_{\mathrm{a}}$ remains essentially the same. The case of $q_0 = 1.05$ is an exception. When $q_0 = 1.05$, the core magnetic shear is small, yet $q_{\mathrm{a}}$ is the highest. This relates to the property that $q_0 = 1.05$ can stabilize the $m = 1/n = 1$ internal kink mode. Figures 1(e) and (f) indicate that the pressure profile and current density profile change largely in synchrony. Specifically, as $q_0$ decreases, both profiles tend to become more peaked, and the current becomes more centrally concentrated.

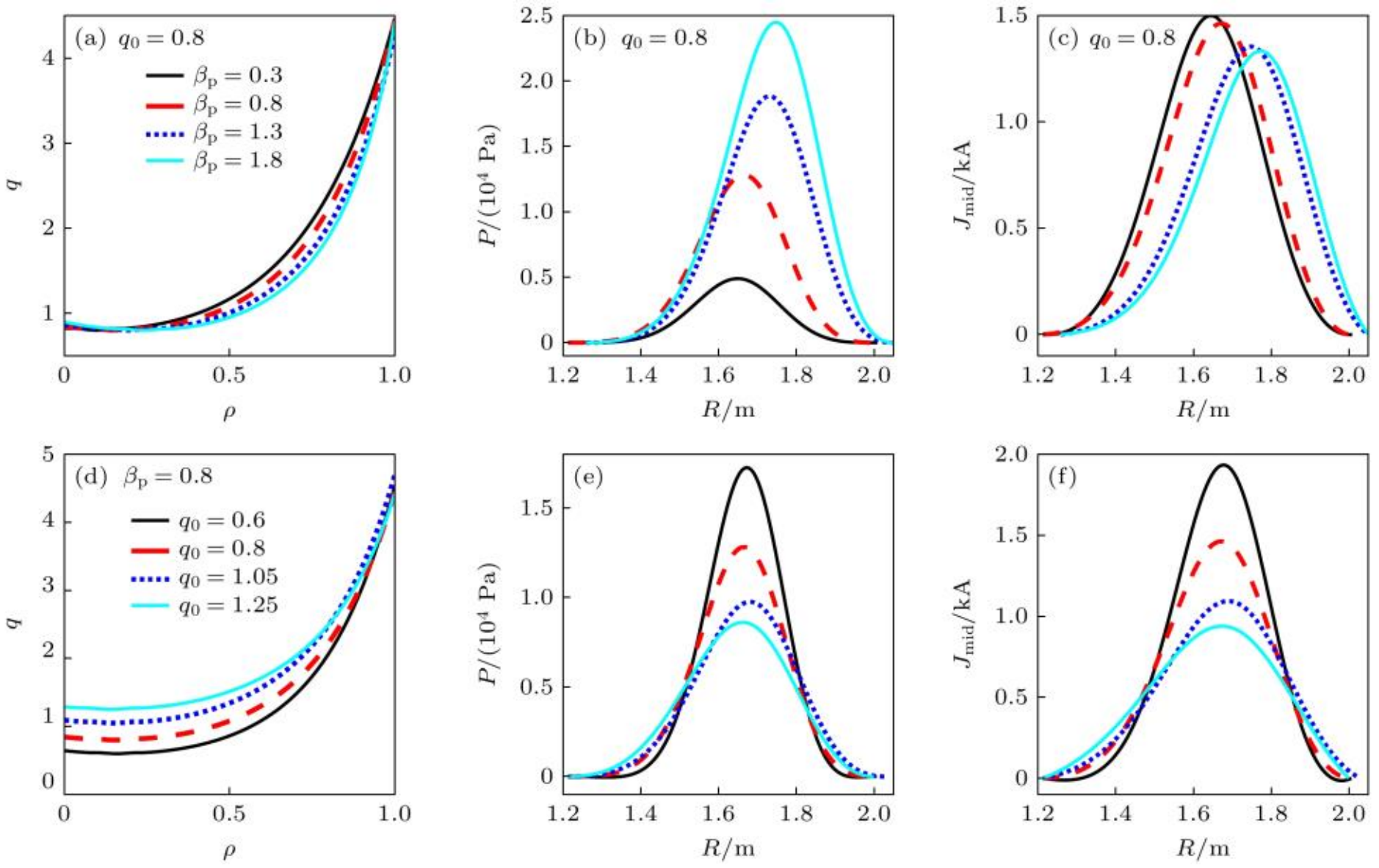

**Fig. 1** At $q_0 = 0.8$ and for different $\beta_{\mathrm{p}}$ in limiter discharge #9492, (a) safety factor ($q$), (b) equilibrium pressure, and (c) current density profiles; and at $\beta_{\mathrm{p}} = 0.8$ and for different $q_0$ in limiter discharge #9492, (d) safety factor ($q$), (e) equilibrium pressure, and (f) current density profiles; here, $R$ and $\rho$ represent major and normalized minor radii, respectively.

Based on the constructed equilibrium, the GATO code[36] is used to calculate the stability of kink modes under different toroidal mode numbers ($n$). The growth rate $\gamma$ is normalized by the poloidal Alfvén frequency $\omega_{\mathrm{A}} = [B_0^2/\mu_0 \rho R_0^2 q_0^2]^{1/2}$ to obtain the eigenvalue $\lambda (\equiv (\mathrm{i}\gamma)^2/\omega_{\mathrm{A}}^2)$. Here, $\rho$ denotes the mass density. To avoid confusion with transient equilibrium changes, this study focuses on the fastest-growing instability (i.e., the case with the maximum growth rate). If $|\lambda| \equiv \gamma^2/\omega_{\mathrm{A}}^2 > 10^{-4}$, the equilibrium is unstable; if $|\lambda| \leqslant 10^{-5}$, the equilibrium is considered stable. If $10^{-5} < |\lambda| \leqslant 10^{-4}$, the mode structure must be examined to determine stability; specifically, if the mode exhibits a highly localized structure, the equilibrium is stable; otherwise, it is considered unstable.

# 3 Kink Instability

Figure 2 illustrates the basic characteristics of sawtooth discharges in HL-2A with limiter and divertor configurations. The figure presents the stability calculation results for these two types of discharges at $q_0 = 0.95$ and $1.05$. In terms of the eigenvalue $\lambda$, both plasma discharges are unstable when $q_0 = 0.95$ (with $|\lambda| > 10^{-4}$), whereas both types of plasmas are stable when $q_0 = 1.05$ (with $|\lambda| < 10^{-5}$). This represents a typical characteristic of sawtooth discharges.

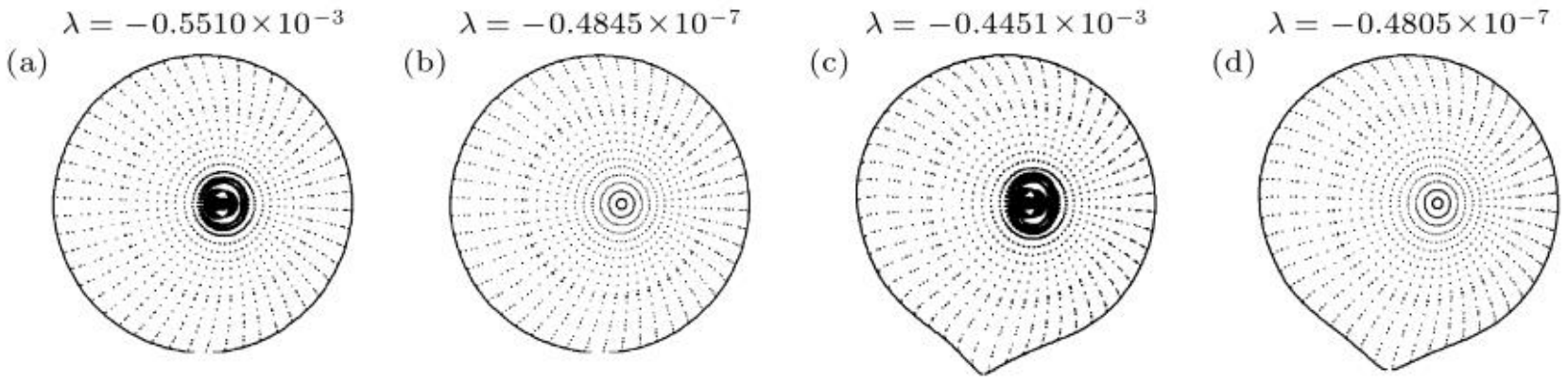

**Fig. 2** MHD stabilities of the plasmas in HL-2A limiter (a), (b), and divertor (c), (d) typical sawtooth discharges with the parameters (a), (c) $q_0 = 0.95$; (b), (d) $q_0 = 1.05$.

## 3.1 Influence of the $\beta$ Effect on Kink Modes

We next investigate the evolution of kink modes during sawtooth discharges in limiter configurations (Figs. 3-6) and divertor configurations (Fig. 7). Figure 3 presents the poloidal cross-section projections of plasma perturbations and the Fourier decomposition of modes at various $\beta_{\mathrm{p}}$ values for low $q_0$ $(= 0.6)$. Generally, the internal $(1,1)$ kink mode remains unstable when $q_0 < 1$. However, Fig. 3(a) indicates that the plasma is stable when $\beta_{\mathrm{p}}$ is as low as 0.1, even though $q_0 = 0.6 \ll 1$. This stability is evidenced by the squared normalized growth rate of the plasma, $\lambda < 10^{-5}$. Under these conditions, $\beta_{\mathrm{t}} = 0.037\%$ and the normalized beta $\beta_{\mathrm{N}}^{\mathrm{c}} = 0.12$. Thus, the internal kink mode can be stabilized at very low $\beta$ levels. The internal kink mode becomes unstable when $\beta_{\mathrm{p}} > 0.3$. Furthermore, the linear growth rate increases with $\beta_{\mathrm{p}}$, indicating that instability intensity strengthens with increasing $\beta$. Figures 3(b), (d), (f), and (h) show that the mode structure remains fundamentally similar across different $\beta_{\mathrm{p}}$ values, with the $(1,1)$ internal kink mode as the dominant harmonic. However, the amplitudes of the $(2,1)$ mode and other higher-*m* harmonics gradually increase with $\beta_{\mathrm{p}}$. This trend suggests that external kink instabilities strengthen as $\beta$ increases.

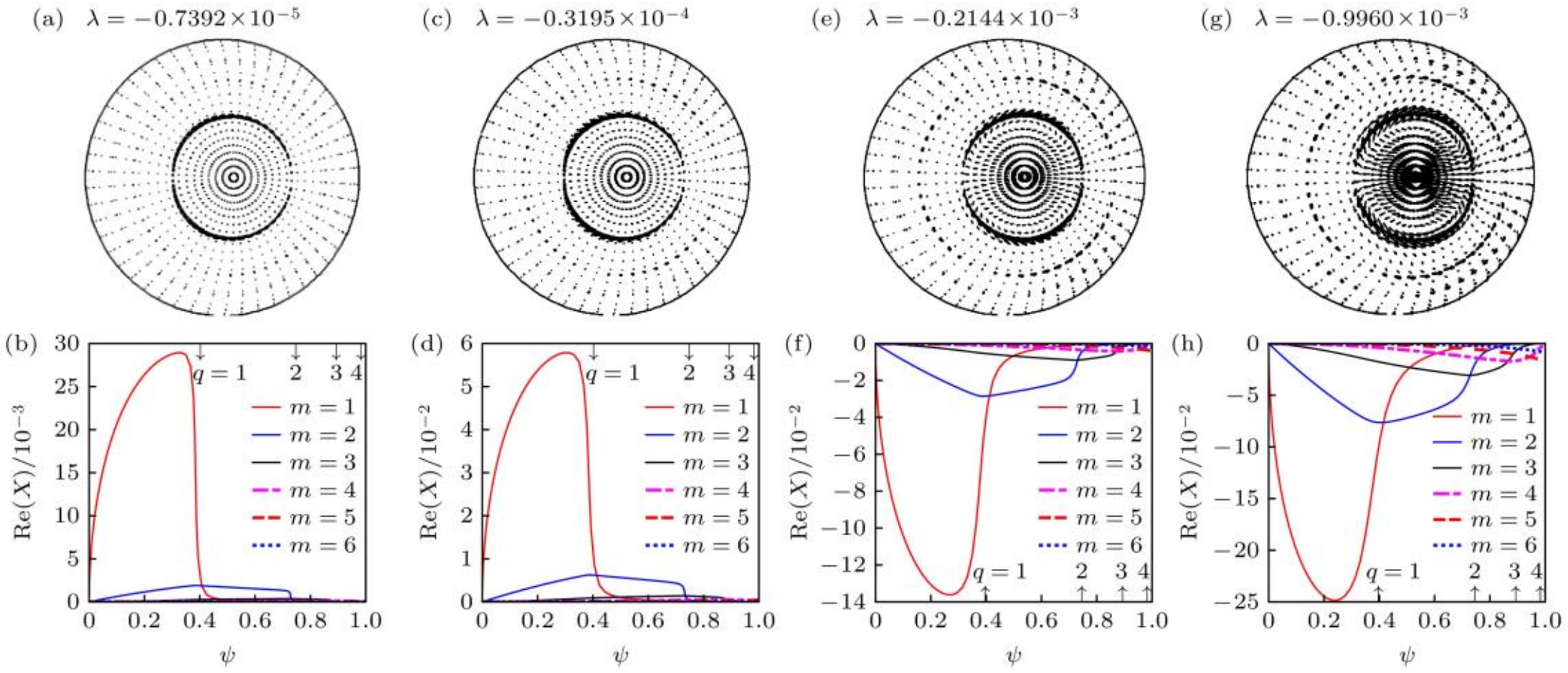

**Fig. 3** $\beta$ effects on kink modes in discharge #9492 when parameter $q_0 = 0.6$: (a), (b) $\beta_{\mathrm{p}} = 0.1$; (c), (d) $\beta_{\mathrm{p}} = 0.3$; (e), (f) $\beta_{\mathrm{p}} = 0.8$; (g), (h) $\beta_{\mathrm{p}} = 1.3$; $\mathrm{Re}(X)$ in the figures represent the real part of radial perturbation displacement of the plasma.

## **3.2** Effect of $\boldsymbol{q}_0$ on the internal kink mode

Figures 4 and 5 illustrate the plasma stability states at fixed $\beta_{\mathrm{p}}$ and varying $q_0$. These figures comprehensively demonstrate the influence of $q_0$ on plasma instability under conditions of both low and high $\beta$. First, Figure 4 indicates that at low $\beta$ (e.g., $\beta_{\mathrm{p}} = 0.3$), the plasma remains unstable when $q_0 < 1$ (including $q_0 = 0.8$ and $0.95$ as shown). The dominant instability is the $(1,1)$ internal kink mode. When $q_0$ increases above $1$, the $(1,1)$ mode is stabilized, and the plasma becomes stable.

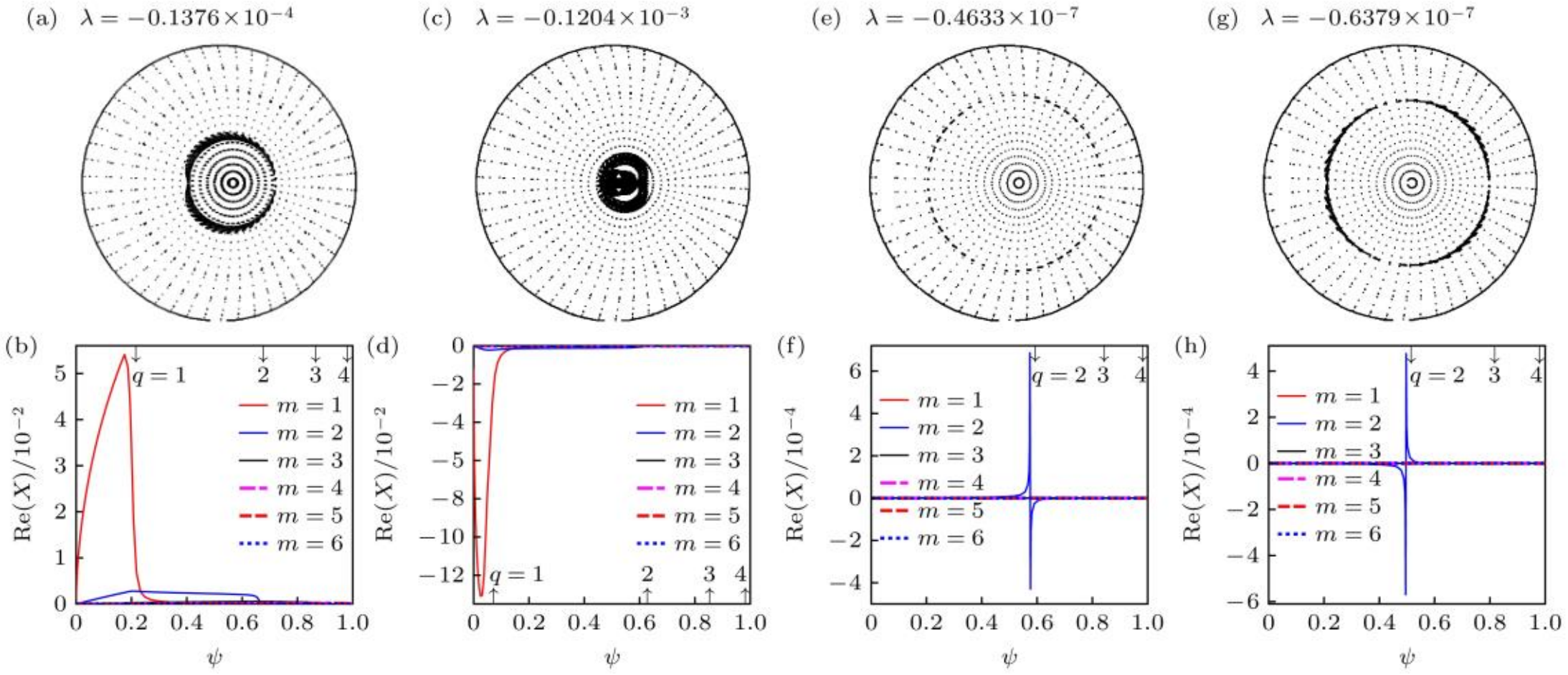

**Fig. 4** $q_0$ effects on internal kink modes when parameter $\beta_{\mathrm{p}} = 0.3$: (a), (b) $q_0 = 0.8$; (c), (d) $q_0 = 0.95$; (e), (f) $q_0 = 1.05$; (g), (h) $q_0 = 1.25$.

A comparison of Figures 4(a) and 4(c) reveals that in the low $\beta$ operating regime with $q_0 < 1$, a further reduction in $q_0$ does not increase the instability strength. Instead, the growth rate decreases. Prior to a sawtooth crash, discharges tend to operate in the $q_0 = 0.6 - 0.8$ range rather than in the parameter space where $q_0$ is slightly less than $1$ (e.g., $q_0 = 0.95$). This preference occurs because the plasma is more stable in this range than at $q_0 = 0.95$. Interestingly, similar results were obtained in earlier experiments (see, for example, Ref. [24]).

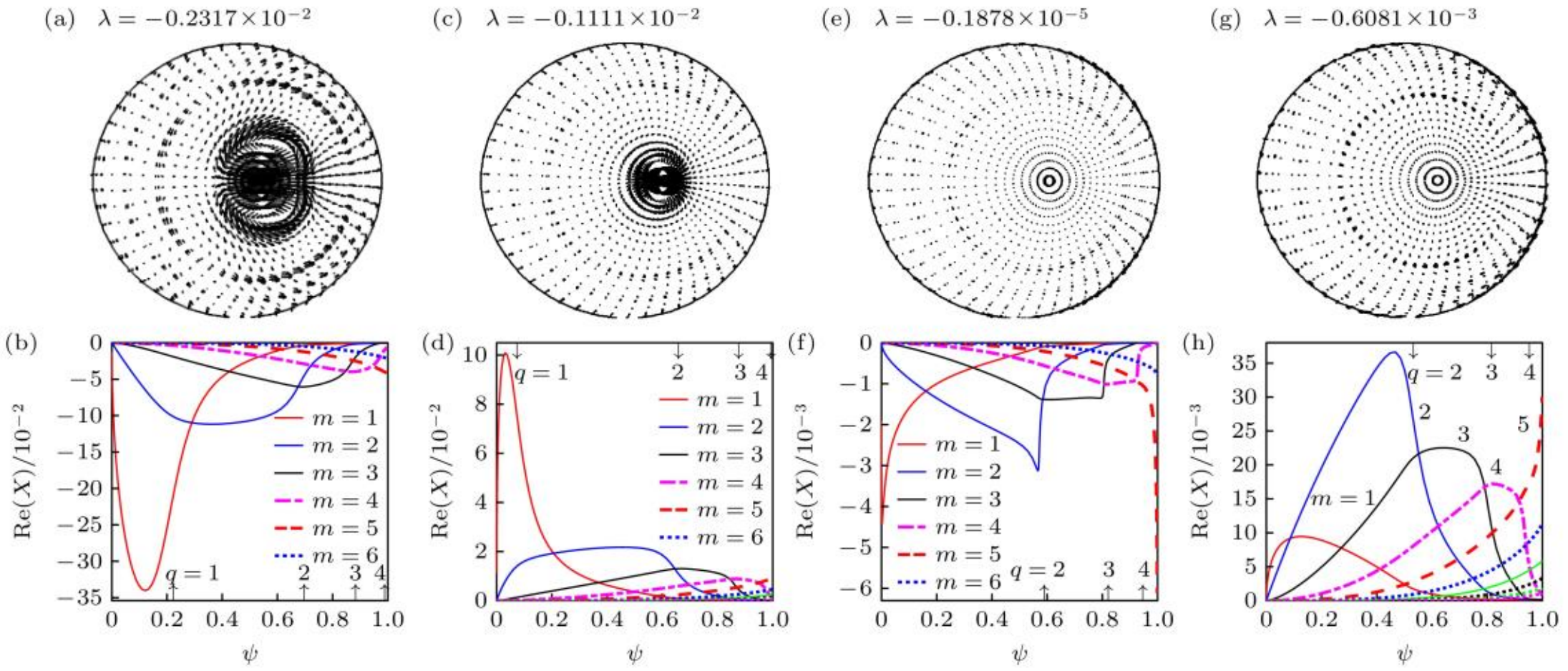

**Fig. 5** $q_0$ effects on internal kink modes when parameter $\beta_{\mathrm{p}} = 1.8$: (a), (b) $q_0 = 0.8$; (c), (d) $q_0 = 0.95$; (e), (f) $q_0 = 1.05$; (g), (h) $q_0 = 1.25$.

In summary, the internal kink mode responsible for sawtooth instability requires $q_0 < 1$. Increasing $q_0$ above $1$ typically suppresses this mode. Although reducing magnetic shear at higher $q_0$ affects other aspects of MHD stability, the overall kink drive decreases as $q_0$ increases in a parabolic current profile. When $q_0$ is slightly greater than $1$, the magnetic shear is higher than at high $q_0$ values. This condition favors other MHD stability aspects, particularly by maximizing the critical $\beta$ for driving kink instabilities.

The situation changes somewhat when $\beta$ is very high. As the $\beta$ limit is approached, the plasma remains stable only when $q_0$ is slightly greater than 1. Instability occurs when $q_0$ is below $1$ or significantly above $1$. As shown in Figure 5, once $\beta$ reaches the stability threshold ($\beta_{\mathrm{p}} = 1.8$), the plasma is stable only if $q_0$ is slightly above $1$. For other $q_0$ values, including $q_0 < 1$ and $q_0$ significantly exceeding $1$, the plasma becomes unstable. When $q_0 < 1$, the most unstable harmonic is the $(m, n) = (1,1)$ internal mode. When $q_0 > 1$, the most unstable harmonics are external modes such as the $(2,1)$ mode, with considerable intensity in other high-$m$ harmonics. Therefore, sawtooth discharges must operate within a $\beta$ range below the kink mode limit. Furthermore, comparing $q_0 = 1.05$ (Figure 5(e)) and $q_0 = 1.25$ (Figure 5(g)), a relatively lower $q_0$ helps reduce the growth rate of external kink instabilities when $q_0 > 1$. Specifically, when $q_0 > 1$, a lower $q_0$ corresponds to a lower $\beta$ threshold for driving external kink instabilities.

Comparing Figure 5 with Figure 4, plasma instability is significantly higher at high $\beta_{\mathrm{p}}$ than at low $\beta_{\mathrm{p}}$ when $q_0 < 1$. At higher $\beta$, the development of $(1,1)$ internal kink instability may trigger internal reconnection, leading to sawtooth collapse. This process raises $q_0$ above 1, thereby stabilizing the internal kink mode. However, as heating continues, the core electron temperature rises and current density increases. The current profile sharpens again, causing $q_0$ to drop below 1. The internal kink mode becomes unstable again, and a new cycle of internal reconnection occurs as the instability develops. Nevertheless, as long as $\beta$ does not exceed the operational $\beta$ limit, the plasma will not undergo a major disruption, allowing the discharge to continue.

## 3.3 High-$n$ Kink Mode

Porcelli et al.[16] proposed a theory on the sawtooth oscillation period, suggesting that sawtooth behavior can be modified by altering the instability threshold. Porcelli's theory is valid only when the precursor to the sawtooth crash is the $m = 1/n = 1$ mode. However, Wang et al.[23] and Li et al.[37] found that when the initial $q$ profile is non-monotonic, the sawtooth crash precursor exhibits high $n$ rather than the $m = 1/n = 1$ kink mode. Multiple flux tubes form prior to the sawtooth crash. In the nonlinear phase, the dominant mode transitions from higher $n$ to $n = 1$ through mode coupling, with the final pressure crash still dominated by the $(1,1)$ mode. In contrast, the $q$ profile investigated in this study is monotonic. To compare with the aforementioned results for non-monotonic $q$ profiles, we verify the significance of high $n$ modes relative to the $n = 1$ mode in macroscopic instabilities under monotonic $q$ profiles. Figures 6 and 7 present multi-$n$ kink modes for lower and higher $q_0$, respectively. The results indicate the dominance of the $n = 1$ kink mode in sawtooth discharges. When $q_0 = 0.8$, the absolute value of the growth rate eigenvalue for the $n = 1$ mode is $|\lambda| > 10^{-5}$, indicating instability, as shown in Figure 4(a). Furthermore, as illustrated in Figure 6, the absolute eigenvalue for the $n = 2$ mode is $|\lambda| < 10^{-5}$, indicating stability. Although the absolute growth rate eigenvalue $|\lambda|$ for the $n = 3$ mode exceeds $10^{-5}$, Figure 6(d) shows that its mode structure is highly localized, implying that the plasma is effectively stable. In other words, under conditions of low $q_0$ and low $\beta$, only the $n = 1$ mode is potentially unstable, while modes with $n > 1$ remain stable.

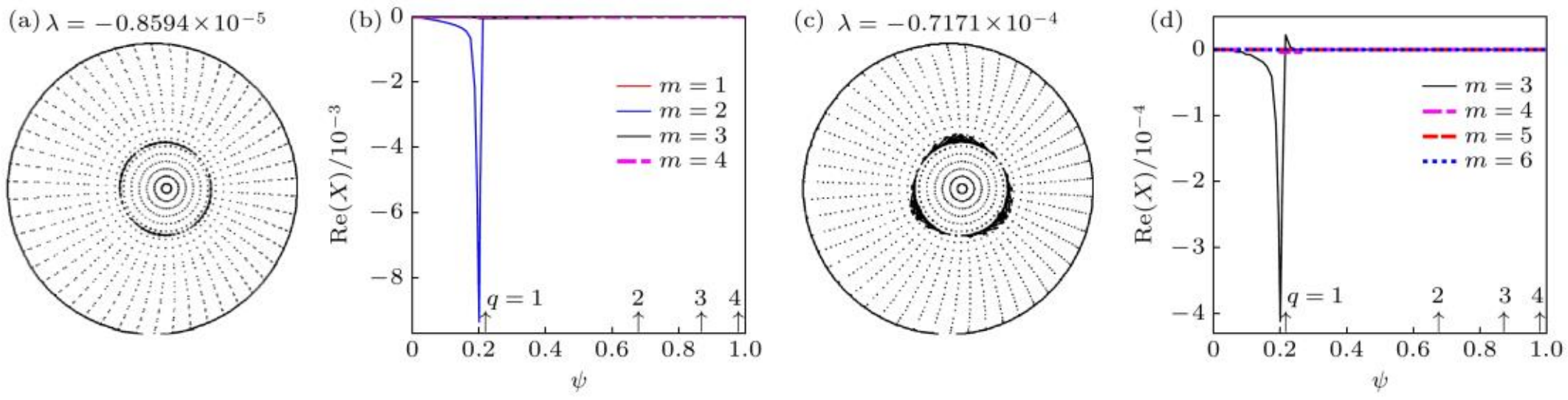

**Fig. 6** Variation of kink instability against $n$, parameters as $q_0 = 0.8$ and $\beta_\mathrm{p} = 0.3$: (a), (b) $n = 2$; (c), (d) $n = 3$.

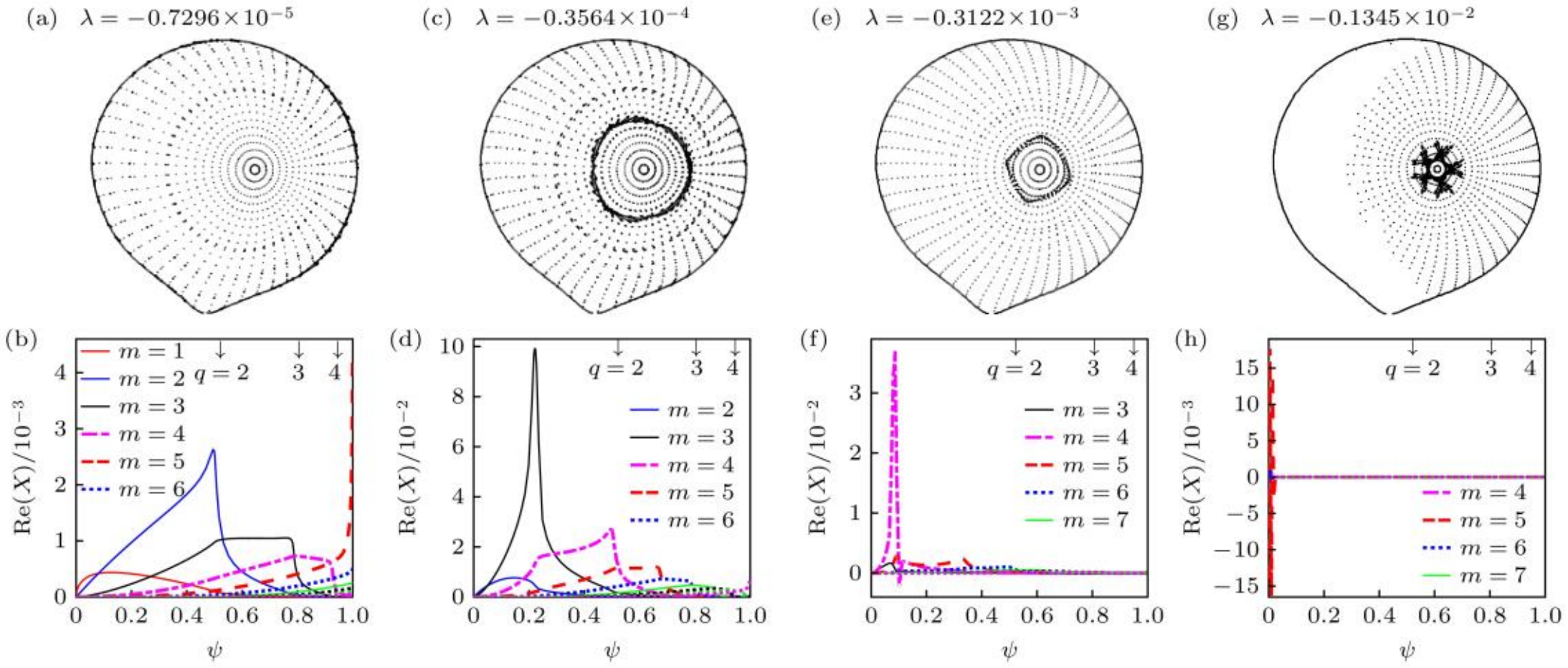

**Fig. 7** Variation of kink instability against $n$ in discharge #16074 with the parameters as $q_0 = 1.25$ and $\beta_{\mathrm{p}} = 1.71$: (a), (b) $n = 1$; (c), (d) $n = 2$; (e), (f) $n = 3$; (g), (h) $n = 4$.

When $q_0 > 1$, the mode can become unstable only at high $\beta_{\mathrm{p}}$. Figure 7 illustrates the multi-$n$ kink modes for $q_0 = 1.25$ and $\beta_{\mathrm{p}} = 1.71$. The growth-rate-related eigenvalue for the $n = 1$ mode satisfies $|\lambda| < 10^{-5}$, indicating stability. The $n = 3$ mode exhibits a highly localized structure, implying that the plasma is effectively stable. For modes with $n > 4$, the perturbations fluctuate abruptly between positive and negative values. These represent numerical artifacts, and the plasma remains effectively stable. The $n = 2$ mode is distinct. Its eigenvalue satisfies $|\lambda| > 10^{-5}$, and its mode structure (Figure 7(d)) lacks strong localization. This suggests potential instability. Indeed, $n = 2$ kink modes have been observed to dominate in certain discharges on devices such as JET[38]. However, under general conditions, even if the $n = 2$ mode is weakly unstable, the plasma can maintain marginal stability. The $n = 1$ mode remains dominant. We analyze this phenomenon below.

Figures 6 and 7 demonstrate that when the $n = 1$ mode is stable, other high-$n$ modes are generally stable. In specific cases, the $n = 2$ mode may become unstable. However, these instances typically involve weakly unstable modes dominated by the $n = 1$ component, which does not compromise overall plasma stability. In summary, the $n = 1$ kink mode dominates during sawtooth discharges. This dominance provides the physical basis for calculating the operational $\beta$ limit under sawtooth conditions. As $n$ increases, the poloidal mode number $m$ of harmonics with significant perturbation amplitudes also increases. Consequently, the harmonic wavelength shortens, and the mode structure becomes increasingly localized. Physically[30], the $n = 1$ mode dominates because long-wavelength perturbations determine kink instability. The linear growth rate of high-$n$ modes does not directly correlate with their dominance in the plasma. As $n$ increases, the perturbation wavelength decreases rapidly. Although the mode growth rate may increase, several physical effects mitigate its impact on macroscopic instability. These effects include the shorter perturbation wavelengths of

high-$n$ modes, their higher degree of structural localization, and the higher poloidal mode numbers $m$ of the decisive harmonics. Such harmonics contribute less to global instability. Furthermore, the shorter wavelengths of high-$n$ modes lead to faster nonlinear saturation. This factor also explains why high-$n$ modes exert less influence on macroscopic instability than low-$n$ modes.

## 3.4 $n = 1$ Kink $\beta$ Limit

The preceding analysis indicates that the operational $\beta$ limit for sawtooth discharges can be determined by the $n = 1$ kink mode $\beta$ limit. Figure 8 illustrates the variations in internal inductance $l_{\mathrm{i}}$ and the kink limit $\beta_{\mathrm{N}}^{\mathrm{c}}$ with respect to $q_0$ at the critical stability threshold of the $n = 1$ mode for both limiter and divertor configurations. As shown in Figure 8(a), achieving stable discharges at maximum $\beta$ requires a lower internal inductance $l_i$ as $q_0$ increases. The value of $l_{\mathrm{i}}$ decreases monotonically with increasing $q_0$, indicating a linear relationship between $l_i$ and $q_0$. For limiter configuration discharges, the relationship between $l_{\mathrm{i}}$ and $q_0$ is given by $l_{\mathrm{i}} \equiv y_{l_{\mathrm{i}}} = -0.25q_0 + 1.32$. Increasing $q_0$ enhances kink mode stability by reducing $l_{\mathrm{i}}$, which increases shear near the plasma edge region. Similarly, the expression for the relationship between $l_i$ and $q_0$ in typical divertor configuration discharges is $l_{\mathrm{i}} \equiv y_{l_{\mathrm{i}}} = -0.28q_0 + 1.42$. The $l_{\mathrm{i}}$ values are similar in both cases, with the divertor configuration being slightly higher than the limiter configuration. A more interesting aspect is the variation of the operational $\beta$ limit ($\beta_N^c$) with $q_0$. As shown in Figure 8(b), $\beta_{\mathrm{N}}^{\mathrm{c}}$ decreases monotonically as $q_0$ increases, eventually reaching minimum values of approximately 1.9 and 1.6, respectively. The relationship between $\beta_{\mathrm{N}}^{\mathrm{c}}$ and $q_0$ is linear. Specifically, for limiter configuration discharges, the relationship is $\beta_{\mathrm{N}}^{\mathrm{c}} \equiv y_{\beta_{\mathrm{N}}^{\mathrm{c}}} = -1.7q_0 + 4$; for divertor configuration discharges, it is $\beta_{\mathrm{N}}^{\mathrm{c}} \equiv y_{\beta_{\mathrm{N}}^{\mathrm{c}}} = -1.45q_0 + 4.07$. This indicates that $\beta_{\mathrm{N}}^{\mathrm{c}}$ is generally slightly higher in the divertor case. Furthermore, the rate of decrease in $\beta_{\mathrm{N}}^{\mathrm{c}}$ with increasing $q_0$ is slower than in the limiter case, representing one of the advantages of the divertor configuration.

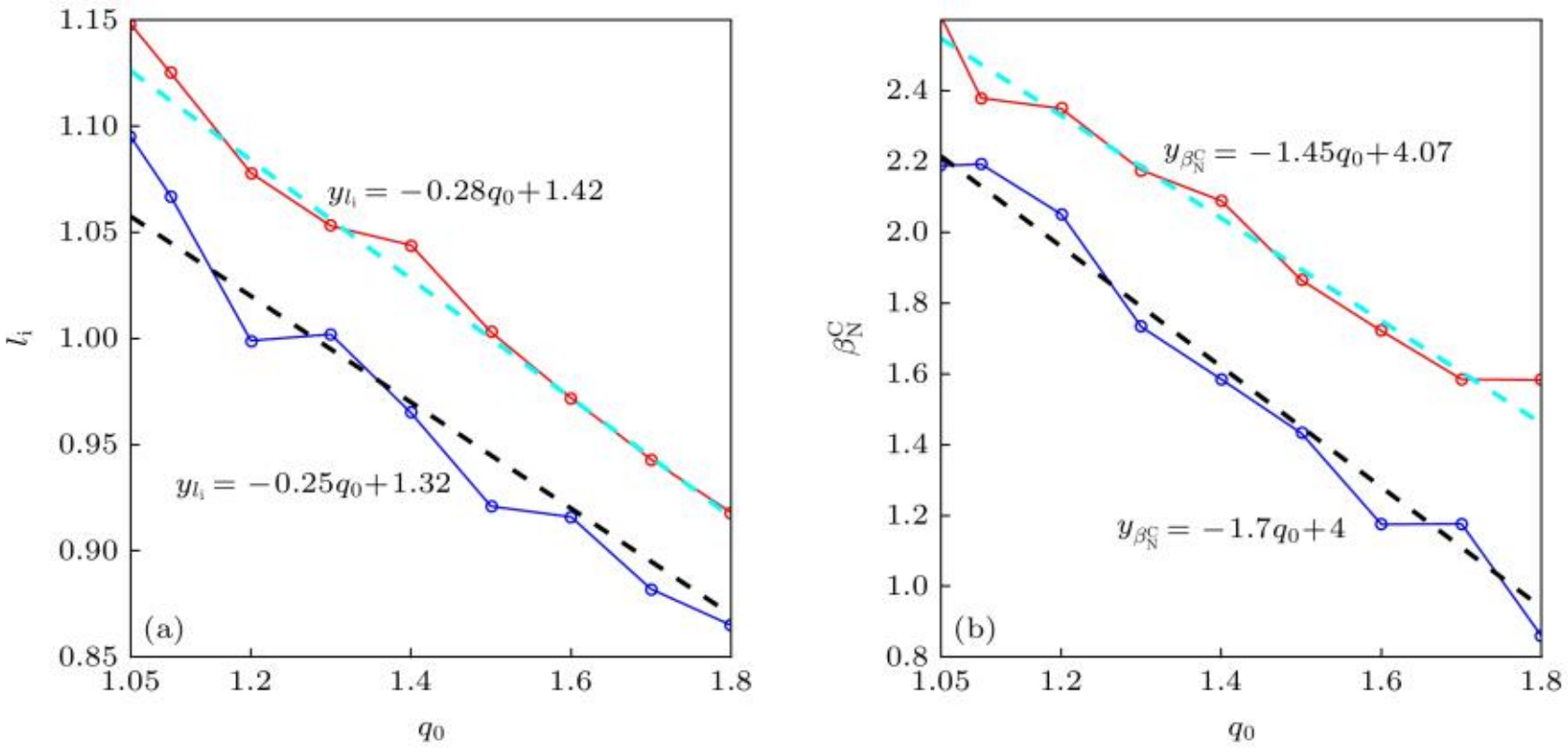

**Fig. 8** (a) Internal inductance $l_{\mathrm{i}}$ and (b) achievable maximum $\beta_{\mathrm{N}}$ ($\beta_{\mathrm{N}}^{\mathrm{c}}$) limited by $n = 1$ kink mode versus $q_0$ in limiter (shown by blue lines) and divertor (shown by red lines) discharges, each parameter takes its value for marginal stability of the modes, the blue and red lines represent the limiter and divertor cases, respectively.

# 4 Results and Discussion

Tables 1 and 2 present the eigenvalues of the kink mode growth rates calculated for limiter and divertor configuration discharges, respectively. These calculations are based on parameters from limiter discharges #9492 and divertor discharges #16704 under varying $q_0$ and $\beta_{\mathrm{p}}$ conditions. The eigenvalues in the tables indicate that the plasma is completely stable at $q_0 = 0.6$ when $\beta_{\mathrm{p}} = 0.1$. The plasma exhibits marginal stability when $\beta_{\mathrm{p}} = 0.1$ with $q_0 \leqslant 0.95$, or when $\beta_{\mathrm{p}} = 1.8$ with $q_0 = 0.95$. For circular cross-section plasmas with $\beta_{\mathrm{p}} \leqslant 1$, the eigenvalues for $q_0$ in the range of $0.6 - 0.8$ are significantly lower than those for $q_0 = 0.95$. This suggests that discharges during the sawtooth quiescent phase (requiring $q_0 < 1$) at low $\beta$ tend to operate within the $q_0 = 0.6 - 0.8$ interval. In contrast, for divertor plasmas with $q_0$, the eigenvalue increases as $q_0$ approaches 1. This indicates that discharges during the sawtooth quiescent phase preferentially operate in the region where $\beta_{\mathrm{p}}$ is below but close to 1. The limiter configuration discharges reach the operational $\beta_{\mathrm{p}}$ limit at $\beta_{\mathrm{p}} = 1.85$, while the divertor configuration discharges reach this limit. The calculation method for the beta limit is detailed in Reference [39]. The following discussion is based on these results.

**Table 1 Stability eigenvalues $|\lambda|$ calculated based on HL-2A (limiter) discharge #9492 for different $q_0$ and different $\beta_{\mathrm{p}}$ (unit of eigenvalue: $10^{-5}$).**

| $\beta_{\mathrm{p}}$ | 0.1 | 0.3 | 0.8 | 1.3 | 1.8 | 2.0 |
| --- | --- | --- | --- | --- | --- | --- |
| $q_0 = 0.6$ | 0.7392 | 3.196 | 21.44 | 99.6 | 258.4 | 365.2 |
| $q_0 = 0.8$ | 2.671 | 1.376 | 16.05 | 90.52 | 231.7 | 361.3 |
| $q_0 = 0.95$ | 1.874 | 12.04 | 51.10 | 69.87 | 111.1 | 192.4 |
| $q_0 = 1.05$ | 0.0044 | 0.0046 | 0.0048 | 0.0049 | 0.1878 | 47.15 |
| $q_0 = 1.25$ | 0.0061 | 0.0064 | 0.0066 | 0.0065 | 60.81 | 211.3 |

**Table 2 Stability eigenvalues $|\lambda|$ calculated based on HL-2A (divertor) discharge #16074 for different $q_0$ and different $\beta_{\mathrm{p}}$ (unit of eigenvalue: $10^{-5}$).**

| $\beta_{\mathrm{p}}$ | 0.1 | 0.3 | 0.8 | 1.3 | 1.85 | 2.0 |
| --- | --- | --- | --- | --- | --- | --- |
| $q_0 = 0.6$ | 0.0432 | 3.505 | 22.53 | 95.19 | 283.7 | 342.9 |
| $q_0 = 0.8$ | 3.769 | 6.536 | 16.56 | 81.08 | 255.7 | 331.8 |
| $q_0 = 0.95$ | 4.925 | 4.646 | 5.802 | 44.51 | 111.5 | 153.3 |
| $q_0 = 1.05$ | 0.0045 | 0.0048 | 0.0048 | 0.0048 | 0.2024 | 30.70 |
| $q_0 = 1.25$ | 0.0638 | 0.0064 | 0.0067 | 0.0067 | 27.50 | 125.3 |

## 4.1 The variation of $q_0$ during sawtooth discharge is a dynamic process

Sawtooth instability in tokamak plasmas causes regular periodic reorganization of the plasma around the magnetic axis. The sawtooth cycle includes a quiescent phase, during which plasma density and temperature increase. This is followed by the growth of helical magnetic perturbations and then a rapid collapse of central density and temperature[1]. Simulation analysis of $q_0$ variation during sawtooth instability indicates that the relaxation boundary is the $q = 1$ magnetic surface. During the sawtooth quiescent phase, $q_0$ for circular cross-section plasmas generally ranges from 0.6 to 0.8. For divertor plasmas, $q_0$ tends to be slightly less than 1. As the sawtooth period increases, $q_0$ relaxes back to a value slightly below 1. During sawtooth collapse, $q_0$ relaxes to values around or above 1. The 1/1 internal kink instability appears before sawtooth collapse. Tables 1 and 2 show that when $\beta_{\mathrm{p}}$ is low ($\beta_{\mathrm{p}} < 1$), plasma instability is weaker for $q_0 \ll 1$ than for $q_0 \lesssim 1$. Conversely, when $\beta_{\mathrm{p}}$ is high (e.g., $\beta_{\mathrm{p}} \geqslant 1.3$), plasma instability is weaker for $q_0 \lesssim 1$ and $q_0 \gg 1$. When $\beta_{\mathrm{p}}$ exceeds the operational $\beta$ limit $\beta_{\mathrm{N}}^{\mathrm{c}}$, specifically when $\beta_{\mathrm{p}} > 1.8$ in limiter configuration discharges or $\beta_{\mathrm{p}} > 1.85$ in divertor configuration discharges, external kink modes develop in plasmas with $q_0 > 1$. These modes become the dominant instability, potentially leading to major disruptions.

We focus on circular cross-section plasmas, with stability calculation results shown in Figures 4 and 5 and Table 1. As ohmic heating proceeds, electron temperature rises, causing current peaking and increased peakedness of the current density profile. This leads to a decrease in $q_0$. When $q_0$ drops below $1$, internal kink mode instability occurs. Before sawtooth collapse, the current density profile continues to sharpen, and $q_0$ continues to decrease to $q_0 = 0.6 - 0.8$. Under these parameters, the plasma is in a critically stable state with a relatively low growth rate. This state is easier to maintain than when $q_0 \sim 0.95$ (i.e., $q_0$ is slightly below 1). However, when $\beta_{\mathrm{p}} \gtrsim 0.3$, the internal kink mode remains in an unstable state with a low growth rate. As the instability continues to develop, the plasma undergoes an internal disruption, causing sawtooth collapse. After sawtooth collapse, energy is transported outward, electron temperature drops significantly, and both pressure and current density profiles flatten. This causes $q_0$ to rise to slightly above 1, stabilizing the internal kink mode and returning the plasma to a stable state.

Experimentally, measures such as auxiliary heating are adopted to suppress sawteeth. Internal kinks cause local plasma perturbations, leading to redistribution of pressure and current. Flattened pressure suppresses ballooning modes, while flattened current results in $q_0 > 1$, suppressing internal kinks. As the discharge continues, central temperature rises, and the current begins to peak again. This reduces $q_0$, and when $q_0 < 1$, it drives internal kink instability again.

## 4.2 The impact of $\beta$ variation

Tables 1 and 2 also show the variation of $\beta$ during sawtooth oscillations. Under identical parameters, a larger $\beta$ results in a higher kink mode growth rate and a more global mode structure. As heating proceeds, electron temperature increases, raising plasma thermal pressure and $\beta$. Consequently, the kink mode growth rate increases, enhancing plasma instability. For example, with parameters $q_0 = 0.8$ and $\beta_{\mathrm{p}} = 0.3$, the squared normalized growth rate is $\gamma^2/\omega_{\mathrm{A}}^2 = 1.376 \times 10^{-5}$, indicating a stable plasma state. When $\beta_{\mathrm{p}} = 0.8$ and 1.3, $\gamma^2/\omega_{\mathrm{A}}^2$ are $1.605 \times 10^{-4}$ and $9.052 \times 10^{-4}$, respectively. The plasma is in a weakly unstable state, dominated by the $m = 1/n = 1$ internal kink mode.

As shown in Figure 3, when $q_0 < 1$ and $\beta$ is high, internal kink instability develops rapidly, eventually causing an internal disruption and leading to sawtooth collapse. Before collapse, $\beta$ is relatively high. After collapse, energy transport outward reduces thermal pressure, decreasing the $\beta$ value. The current profile sharpens, causing $q_0$ to drop. When $q_0$ falls below $1$, the $(1,1)$ internal kink mode reappears. As heating continues, $\beta$ gradually rises again, and the discharge evolves toward the next internal disruption cycle. When $q_0 \gtrsim 1$ and $\beta$ is not too high, the plasma remains stable. When $\beta$ increases beyond a critical value, external kink modes develop. This external kink instability destabilizes the plasma, leading to major disruption and discharge termination. Major disruptions generally do not occur as long as the operational $\beta$ limit is not exceeded. However, when $q_0 < 1$, the development of $m = 1/n = 1$ internal kink instability may cause internal disruption and sawtooth collapse. Sawtooth collapse involves energy transport from the interior to the exterior, reducing electron temperature and density, and flattening the pressure profile. Core current density decreases, flattening the current density profile and raising $q_0$. When $q_0$ is slightly greater than 1, the $m = 1/n = 1$ internal kink mode is suppressed.

## 4.3 Operational $\beta$ limit of the device and sawtooth discharge in the ITER project

The maximum $\beta$ value achievable by the device is called the operational $\beta$ limit. At very low $\beta$, such as $\beta_{\mathrm{p}} = 0.1$, the plasma is absolutely stable regardless of the value of $q_0$. As $\beta$ increases, plasma stability depends on the magnitude of $q_0$. When $q_0 < 1$, the $m = 1/n = 1$ internal kink instability dominates, making the plasma unstable when $\beta_{\mathrm{p}} \gtrsim 0.3$. Thus, there is no strict $\beta$ limit in this regime. However, for sawtooth discharges, a $\beta$ limit exists because sawtooth collapse caused by internal disruption raises $q_0$ to slightly above 1, stabilizing the plasma. In each sawtooth cycle, $q_0$ oscillates between values less than and greater than 1. When $q_0 < 1$, the internal kink mode dominates, potentially causing internal disruption and sawtooth collapse. The axial safety factor then becomes $q_0 \gtrsim 1$, and the plasma enters a stable state. Subsequently, core heating reduces $q_0$ below 1 again, initiating the next sawtooth cycle. In summary, the discharge does not terminate when $q_0 < 1$, but the development of external kink modes when $q_0 > 1$ may lead to major disruption. Therefore, the $\beta$ limit for sawtooth discharge is defined by the maximum $\beta$ when $q_0$ is greater than 1, which serves as the operational $\beta$ limit.

Further research (Figures 6-8) indicates that when $q_0 > 1$ and $\beta$ is large, multiple $n$ kink modes appear, but the $n = 1$ mode dominates. It is also found that among all $q_0$ values ($> 1$), the $\beta$ limit is highest when $q_0$ is slightly greater than 1. This limit is identified as the device operational $\beta$. The $\beta$ limit for $q_0$ slightly greater than 1 corresponds exactly to the experimental sawtooth discharge $\beta$ limit. As $q_0$ continues to increase, the $\beta$ limit gradually decreases. Thus, parabolic current profile discharges achieve the highest $\beta$ limit via sawtooth discharge, highlighting the advantage of this regime. Most discharges in the ITER project operate within the sawtooth discharge parameter range. One benefit is that sawtooth collapse facilitates timely impurity exhaust and achieves higher fusion gain. Sawtooth discharge enables the maximum operational $\beta$. Additionally, when sawteeth trigger the transition from L-mode to H-mode, high operational $\beta$ can be achieved in H-mode, realizing high-$\beta$ discharge[40]. Naturally, sawteeth must be controlled during discharge to mitigate the drawbacks of large sawteeth while retaining the benefits of frequent small sawteeth. ITER has three main operating modes: inductive mode, hybrid mode, and steady-state operation mode. Sawteeth often occur during the current ramp-up phase of inductive (ohmic) discharge. In hybrid mode, electron cyclotron current drive (ECCD)[41] can also trigger sawtooth oscillations. Auxiliary heating and driving methods, such as neutral beam injection (NBI) heating[42], lower hybrid current drive (LHCD)[43], and electron cyclotron resonance heating (ECRH)[44], can effectively control or suppress sawtooth oscillations. Sawteeth can trigger L-H transitions, creating conditions for steady-state operation in high-confinement mode (H-mode). During the steady-state operation phase, active control using resonant magnetic perturbations (RMP) combined with plasma parameter optimization is generally employed to achieve stable sawtooth control[33,34].

# 5 Conclusion

Based on HL-2A experimental data, this paper simulated and analyzed MHD equilibrium and stability for different $q_0$ and $\beta_{\mathrm{p}}$ values. It investigated the evolution of kink modes in sawtooth discharge, verified important experimental results related to sawtooth discharge, and validated and developed the physics of sawtooth collapse. The results indicate that: 1) For circular cross-section plasmas, when $q_0$ is slightly less than 1 and $\beta$ is low, a lower $q_0$ corresponds to a smaller growth rate. This may represent a long-lasting equilibrium configuration during the sawtooth quiescent phase. However, for divertor plasmas, $q_0$ is slightly below 1 during the sawtooth quiescent phase. 2) When $q_0$ is slightly greater than 1, the internal kink mode is stabilized. Equilibrium can be stable at medium or large $\beta_{\mathrm{p}}$. A higher $q_0$ leads to a larger growth rate. The equilibrium with $q_0$ slightly greater than $1$ is a configuration capable of achieving the maximum operational $\beta$. Sawtooth collapse results from the slow development of $m = 1/n = 1$ internal kink mode instability, causing an internal disruption (since the perturbation is confined within the core $q < 1$ magnetic surface, it is an internal disruption). Thus, collapse begins with the nonlinear growth of the $(1,1)$ mode. This paper also explores the significance and application of sawtooth discharge in predicting the device operational $\beta$ limit. It discusses the variation of the $n = 1$ kink $\beta$ limit with $q_0$ for limiter and divertor configuration discharges. The findings reflect that sawtooth discharge can achieve the highest operational $\beta$, holding a special position in tokamak experiments.